\documentclass[11pt]{article}
\usepackage{tikz}
\usepackage[T1]{fontenc}
\usepackage[utf8]{inputenc}
\usepackage{amsmath,amssymb,booktabs,array,geometry}
\usepackage[colorlinks=true,linkcolor=blue,citecolor=blue,urlcolor=blue]{hyperref}
\newcommand{\doi}[1]{\href{https://doi.org/#1}{doi:\,#1}}
\newcommand{\Tr}{\operatorname{Tr}}
\title{A Loop-Back Quantum Lottery with Private Selection of Winning Outcomes}
\author{Luis Adrián Lizama Pérez\\\small Universidad Autónoma Metropolitana, Unidad Lerma, México\\\small\href{mailto:l.lizama@ler.uam.mx}{\texttt{l.lizama@ler.uam.mx}}}
\date{December 1, 2026}
\begin{document}
\maketitle
\begin{abstract}
We propose an in-person quantum lottery in which participants secretly choose which readings will count as a win before visiting a Loop-Back station. The station measures light returned by a passive optical token and issues a final, nonreplaceable receipt before learning the choice. For a public selection rate $m/n$, a cyclic shift combines the choice and the reading into a verifiable award decision. We prove two guarantees. A uniform reading preserves the rate for any choice fixed by the participant. A uniform, hidden choice preserves the rate among issued receipts even when the station chooses the reading it reports. Fair allocation of a fixed quota additionally requires resolution of all entries without selective withdrawal. We derive the fairness criterion for accepted detections under loss and specify how participants register in advance when several stations share a fixed quota.
\end{abstract}
\section{Introduction}
Consider a venue with $k$ tickets and $N$ applicants. Random draws are used to allocate tickets \cite{fifa}. Here lottery denotes random allocation, including allocation without monetary stakes. In-person selection stations can also be activated by the person undergoing selection, as described in the Mexican customs manual \cite{anam}. In the Loop-Back architecture, the station houses both the source and the detectors, and the user carries a passive optical token \cite{lb1,lb2,lb3}. Here the user, Bob, also makes a private choice that enters the award decision.

\begin{figure}[htbp]
\centering
\begin{tikzpicture}[x=1cm,y=1cm,font=\small,
  panel/.style={draw=black!55,rounded corners=2pt,fill=black!3,align=center,minimum height=1.06cm},
  flow/.style={->,>=stealth,thick}, optical/.style={flow,draw=blue!55!black}]
\node[panel,text width=3.15cm] (bob) at (0,0)
  {\textbf{Bob commits}\\Keep $(B,r)$ private.};
\node[panel,text width=3.45cm] (log) at (6.7,0)
  {\textbf{Registry}\\Record $C$ for entry $f$.};
\draw[flow] (bob) -- node[above]{commitment $C$} (log);

\node[panel,text width=3.15cm] (token) at (0,-1.75)
  {\textbf{Passive token}\\Returns the light.};
\node[panel,text width=3.45cm] (station) at (6.7,-1.75)
  {\textbf{Alice's station}\\Source and detectors.};
\draw[flow] (log) -- (station);
\draw[optical] ([yshift=2.5mm]station.west) -- node[above,font=\footnotesize]{outgoing light} ([yshift=2.5mm]token.east);
\draw[optical] ([yshift=-2.5mm]token.east) -- node[below,font=\footnotesize]{optical return} ([yshift=-2.5mm]station.west);

\node[panel,text width=3.45cm] (receipt) at (6.7,-3.55)
  {\textbf{Final receipt}\\Bind $Y$ to $f,C,m,n$.};
\node[panel,text width=3.15cm] (open) at (0,-3.55)
  {\textbf{Bob opens}\\Reveal $(B,r)$.};
\draw[flow] (station) -- node[right,font=\footnotesize]{form $Y$} (receipt);
\draw[flow] (receipt) -- node[above,font=\footnotesize]{Bob checks receipt} (open);

\node[panel,text width=9.95cm] (verify) at (3.35,-5.1)
  {\textbf{Verifier}\quad Check the opening against $C$ and use the recorded $Y$.\\
  Award the prize if $(Y-B)\bmod n<m$.};
\draw[flow] (open.south) -- (open.south |- verify.north);
\draw[flow] (receipt.south) -- (receipt.south |- verify.north);
\end{tikzpicture}
\caption{One lottery entry at a public rate $m/n$. Bob registers a commitment to his winning choice before the optical exchange. The same passive token serves every choice of $B$. The station fixes its reading $Y$ in the receipt before Bob reveals the opening.}
\label{fig:draw}
\end{figure}
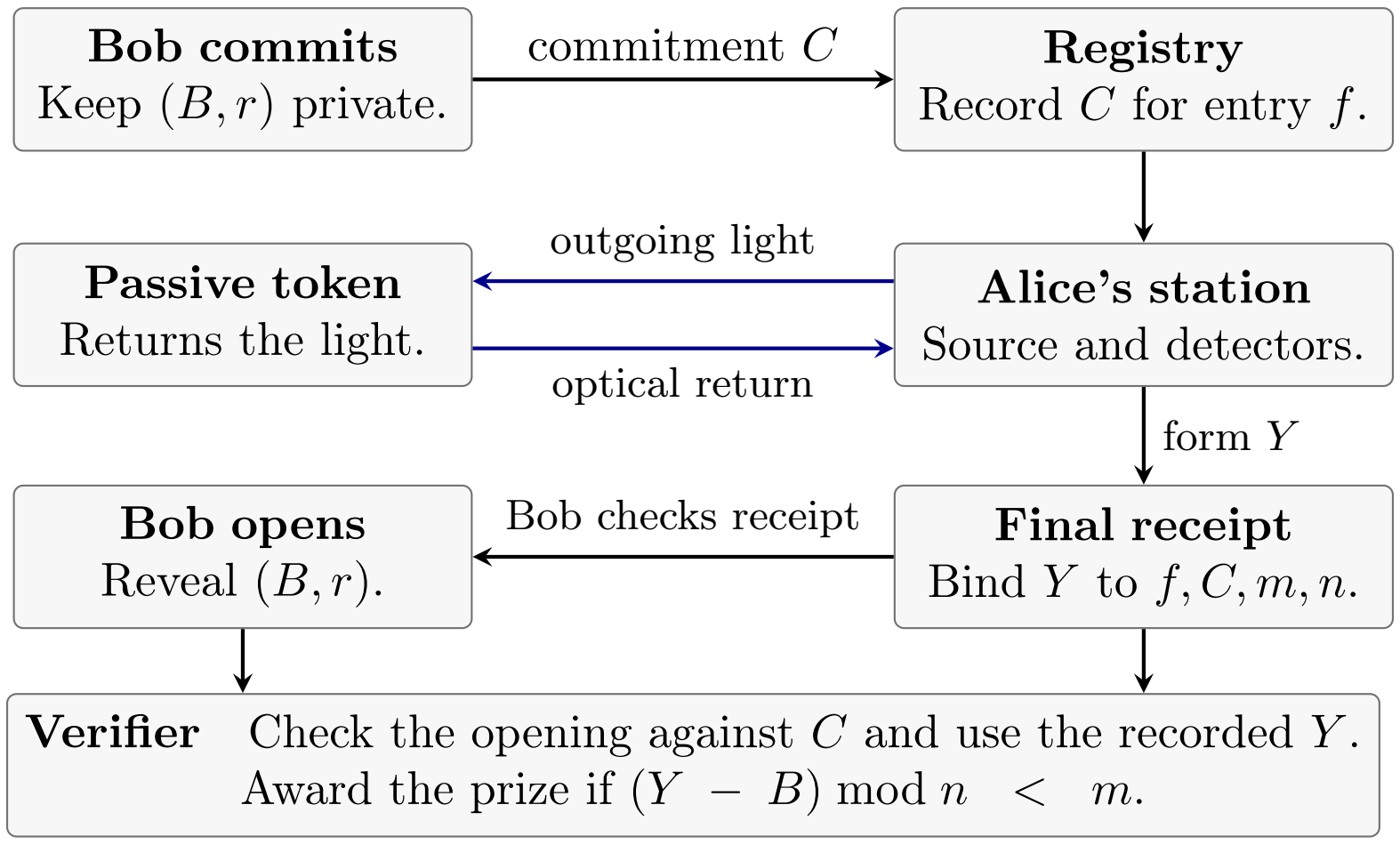

In a binary lottery, Bob might choose to win if the measured polarization is orthogonal. We encode orthogonal as 0 and parallel as 1 relative to a known linear polarization. Bob fixes his choice before the measurement. Alice, the station, records the outcome before Bob reveals his choice. This ordering adapts the classical commitment used in coin flipping \cite{commit}. The optical outcome is generated at the station Bob visits. He can register his choice privately on his phone or another device he trusts. Only the optical token needs to be passive. Figure~\ref{fig:draw} shows how the optical exchange fits between registration and opening.

\section{Lottery protocol}
The rules specify the event, the selection parameters, the measurement encoding, the allowable losses, the deadlines and the treatment of absences. We assume a single entry identifier per participant and a single final receipt per entry. The analysis of a dishonest station requires that it cannot delete or replace an accepted receipt or create conflicting accepted versions. An append-only log with independent witnesses is one possible implementation. A station signature alone leaves the station free to sign two incompatible messages.

\begin{enumerate}
\item \textbf{Private registration.} For entry $f$, Bob chooses $B\in\{0,\ldots,n-1\}$ and uses his own device and fresh private randomness $r$ to compute $C=\mathrm{Com}(\mathrm{event},f,n,B;r)$. The registry records $C$, and Bob retains $(B,r)$. The event and entry must identify an immutable set of rules, and the registry must accept only one commitment per entry. The commitment must hide $B$ and make it infeasible to open the same commitment to two different values \cite{commit}. For small $n$, the secret has little entropy. Publishing only the hash of $B$ would allow its possible values to be enumerated.
\item \textbf{Local measurement.} The station validates the entry and the applicable rate $m/n$ against the public rules (and, for a shared quota, the recorded counters), emits light and measures the returns from the token. Protection against the station requires that the optical state, timing and Bob's observable choices be independent of $B$. The same token serves for every value of $B$. The station generates $Y\in\{0,\ldots,n-1\}$ and gives Bob a final receipt binding the event, entry identifier, $C,n,m,Y$ and the version of the rules.
\item \textbf{Opening and decision.} After checking the receipt and its acceptance in the registry, Bob reveals $(B,r)$. The verifier checks the opening and the range of $B$ and awards the prize if $(Y-B)\bmod n<m$. Once an entry has been used, it cannot be used to request another reading. A missing or invalid opening is recorded as an exception.
\end{enumerate}

Appendices A and B give the optical proof, the three-outcome variant and the characterization under loss. Appendix~\ref{app:composicion} connects these results to the award rule for a private choice. Appendix D proves uniform sampling over subsets.
\section{Optical measurement and symmetrization}
The simplest polarization implementation admits one photon in a single input mode with linear polarization reference $|\psi\rangle$. The receiver trusts its analyzer, both detection arms and a private, unbiased choice. Immediately before the analyzer, Alice applies either $I$ or $R=-i\sigma_y$ with equal probability. The projector onto the parallel polarization, $\Pi=|\psi\rangle\langle\psi|$, satisfies $R^\dagger\Pi R=I-\Pi$. The measurement effects for the two labels are therefore
\[
 M_1=\tfrac12(\Pi+R^\dagger\Pi R)=I/2,\qquad M_0=I/2 .
\]
For any return state $\rho_{QE}$, including one entangled with memory $E$, the subnormalized state of $E$ for label $j$ is $\mathrm{Tr}_Q[(M_j\otimes I)\rho_{QE}]=\rho_E/2$. If the probability of a parallel outcome is $0.9$ with no rotation, it is $0.1$ with the rotation, giving an average of $0.5$. The labels refer to the polarization measured after Alice's operation. Randomization requires a trusted physical choice, which can be implemented, for example, with two balanced passive arms whose analyzers have interchanged output labels.

A second implementation groups clicks by output arm of a balanced nonpolarizing beam splitter with vacuum in its second input. In the ideal model, polarization and path factorize, giving the same effects $I/2,I/2$. Here $0,1$ label paths. The terms orthogonal and parallel apply only to the polarization implementation. Each station must specify which measurement it uses.

In the presence of loss, let $A=M_0+M_1$ be the effect for an accepted click. Binary fairness for every input with positive acceptance probability is equivalent to $M_1=A/2$. Indeed, the numerator of the bias among accepted clicks is $\mathrm{Tr}[(M_1-A/2)\rho]$, which vanishes for every state precisely when this identity holds. With a 50:50 splitter and arm efficiencies of $0.8$ and $0.6$, the conditional probability of the first arm is $0.8/(0.8+0.6)=4/7$. The nominal splitting ratio alone does not establish uniformity.

\section{Award rule and fairness guarantees}
On $\mathbb Z_n$, define $W=\mathbf{1}\{(Y-B)\bmod n<m\}$. Each choice by Bob determines a set of $m$ winning readings. The station generates $Y$ from bits that are conditionally uniform on each valid return. For $n>1$, it reads $b=\lceil\log_2 n\rceil$ bits as an integer $x$ and accepts $Y=x$ if $x<n$. Other blocks are discarded within the same entry. Exact generation from random bits has classical precedents \cite{lumbroso}. Each block is accepted with probability $n/2^b$, so the mean number of valid returns consumed is $b2^b/n$. When $m=0$ or $m=n$, the decision is already fixed; for these endpoints the rules may prescribe a canonical receipt value $Y=0$ without sampling bits.

\begin{table}[ht]\centering\small
\caption{Single-entry examples for different public selection rates and private choices.}
\begin{tabular}{@{}ccclc@{}}\toprule
Rate & $(m,n)$ & $B$ & Winning readings $Y$ & Mean valid bits used\\\midrule
$50\%$ & $(1,2)$ & 0 & 0 & 1\\
$25\%$ & $(1,4)$ & 1 & 1 (bit string 01) & 2\\
$75\%$ & $(3,4)$ & 3 & 3, 0, 1 & 2\\
$10\%$ & $(1,10)$ & 7 & 7 & 6.4\\
$40\%$ & $(2,5)$ & 4 & 4, 0 & 4.8\\\bottomrule
\end{tabular}\end{table}

\paragraph{Proposition 1 (honest station).} For each $B$ fixed before the reading, if $Y$ is uniform conditional on prior information, then $\Pr(W=1\mid B)=m/n$. Exactly $m$ values of $Y$ win. The binding property prevents Bob from changing $B$ after learning $Y$, up to the cryptographic advantage of breaking the commitment. For $(m,n)=(1,4)$ and $B=1$, Bob needs the bit string 01: orthogonal followed by parallel.

\paragraph{Proposition 2 (honest participant).} Suppose $B$ is uniform and independent of everything the station observes up to receipt issuance. For each reading $Y=y$ fixed from that view, $\Pr(W=1\mid Y=y)=m/n$ whenever the conditioning event has positive probability. The winning values of $B$ are $y,y-1,\ldots,y-m+1$ modulo $n$. The same count applies when conditioning on the station's decision to issue the receipt, provided it makes that decision without information about $B$. For a computationally hiding commitment and an efficiently computable award predicate, the operational statement is indistinguishability against an efficient adversary. Replacing the actual commitment with one generated for a fixed message changes the joint probability of issuing a receipt and obtaining a win by at most a negligible amount, assuming secure parameters and no leakage. The conditional bound can weaken if receipt issuance is very rare. A signature authenticates a receipt but does not by itself prevent conflicting receipts or certify its optical origin.

Selective opening changes the observed statistics. The propositions concern the outcome fixed when the receipt is issued. If Bob opens only when he wins, for example, 100\,\% of valid openings can be winners even though the probability of a winning outcome per issued receipt remains $m/n$ under the relevant proposition. In an individual lottery, the rules may specify that failure to open exhausts the entry without a prize. Reports should distinguish entries, receipts, openings and exceptions and state the denominator used for each rate. A station can deny service. The protocol alone also cannot compel delivery of a prize after a valid opening.

\section{Fixed-quota allocation}
For $N$ participants and $k$ available places, the classical sequential method uses $p_i=m_i/n_i$, with $n_i=N-i+1$ turns and $m_i$ places remaining \cite{vitter}. Fixing the order in advance resolves the apparent dependence of registration on a future quota. First close the roster and fix its order independently of the hidden choices. Then, before the lottery begins, each participant commits to $B_i$ in $\mathbb Z_{n_i}$. The denominator always counts the remaining turns, even when the fraction can be reduced. The recorded history determines the numerator later, before $Y_i$ is generated. For example, with $N=4,k=2$, the second participant already knows that $n_2=3$. If she chose $B_2=2$, she wins only with $Y_2=2$ after a first-turn win, and with either $Y_2=2$ or $0$ after a first-turn loss.

The stations reserve and confirm each turn in serializable order, with $m_{i+1}=m_i-W_i$. Assuming the relevant fairness proposition holds conditional on every reachable history, for any fixed subset of $k$ winners, the product of conditional probabilities is $k!(N-k)!/N!=1/\binom Nk$. This result assumes that every turn is resolved according to the rule, without selective suppression. Counting an abandoned winning turn as a loss would invalidate the proof. In particular, when $m_i=n_i$, every remaining turn must win. For an initial proof of concept, we propose testing the individual rate and evaluating the quota under full participation. Any policy for recovering openings or reallocating places requires its own analysis. At either endpoint the rules can still require presentation of the token for a deterministic outcome.

\section{Security and implementation assumptions}
A direct comparator is a credential paired with a local quantum random number generator (QRNG) using the same commitment, receipt and opening. Path-based QRNGs have been demonstrated \cite{stefanov}. A trusted classical generator can also supply randomness for the same mathematical rule. The distinctive Loop-Back requirement is that the measured optical carrier return through the device presented at the station. Protection against a station that declares an arbitrary reading comes from the hidden choice and the order of the records. Challenge--response optical keys address object authentication \cite{goorden}. A reflector that returns a photon does not by itself establish identity.

Quantum and semi-quantum lottery protocols have been studied by Mishra and Pathak \cite{mishra}, and quantum-blockchain lotteries based on quantum bit commitment have been proposed \cite{sun}. In contrast, our construction combines local optical participation via a passive return token with a classical commitment and a cyclic winning set; it does not claim unconditional security or an advantage over a trusted random generator for the award rule itself. Source-independent QRNGs accommodate broader optical models \cite{cao}. Plug-and-play coin-flipping experiments and cheat-sensitive weak coin flipping address mutual distrust through their own quantum protocols \cite{pappa,neves}. Our proof combines a single-photon optical assumption for the honest station with classical cryptographic protection for the private choice. Computational claims require commitment security against the intended adversary, including quantum adversaries if post-quantum security is desired. Reproducible selection from a roster and public seed \cite{icann}, traceable quantum beacons \cite{curby}, threshold-signature beacons \cite{drand} and lotteries with verifiable tickets \cite{jackpot} offer alternatives for public auditing. Quantum random number generation for lotteries and finite-inventory management also have separate precedents \cite{pat,gli}.

\section{Experimental validation}
At each station we propose to measure the frequencies of both arms, losses, multiple-detection events and time per turn. Characterization will cover six input polarizations and variations in timing and spectrum within the admitted range. We will check for operational correlations between the physical setting and the registered secret. The test will track activated entries, rejected blocks, receipts, openings and awards separately. We will verify that changing the entry identifier, rate, reading or secret prevents validation of the same award. Experimental characterization and the performance of a network of stations remain open. No experimental performance or certification of the single-photon input assumption is claimed here.

\section{Conclusions}
We have introduced a Loop-Back quantum lottery combining a passive optical token with a private choice of winning readings. The cyclic award rule permits arbitrary rational selection rates $m/n$ without changing the optical configuration. Uniform station readings and uniform hidden participant choices provide complementary fairness guarantees under their respective assumptions. For a closed roster, the sequential rule produces uniform fixed-size subsets when every turn is resolved. Potential applications include the allocation of scarce tickets and appointment slots, as well as randomized institutional sampling.

Future work will focus on an experimental implementation, including the characterization of measurement bias, losses and correlations, the verification of the condition $M_1=A/2$, and comparison with a local QRNG using the same classical verification layer. Extensions to distributed stations, broader optical input models and abort-resilient allocation are also of interest. The present results are theoretical and do not establish unconditional security or experimental performance.
\appendix
\section{Optical selection probabilities}
In Appendices A and B, $S$ denotes direct selection of an optical arm or label, with target probability $p$. The final award in the matching-based lottery is a separate variable, $W$. We use $p=1/2$ to generate the bits from which $Y$ is formed. The receiver admits exactly one photon in one spatial input mode with specified spectral and temporal modes. The other input port of the splitter is in vacuum. The station is trusted, its splitter is polarization insensitive, and ideal detection covers both arms. Bob may prepare any joint state $\rho_{QE}$ of polarization $Q$ and private memory $E$. He may even replace the qubit in this model. Whether the photon must physically pass through the token depends on the port design. The proof characterizes the admitted state and makes no authentication claim for the carrier.

If the transmittance is $p$ and the transmitted arm carries the optical label $S=1$, then before the announcement,
\begin{equation}
\rho_{SE}=[p|1\rangle\langle1|+(1-p)|0\rangle\langle0|]\otimes\rho_E .
\label{eq:ind}
\end{equation}
To establish this identity, for each polarization vector $|\phi\rangle$, the splitter implements
\begin{equation}
|\phi\rangle_Q\longmapsto |\phi\rangle_Q\otimes
(\sqrt{p}|1\rangle_P+e^{i\theta}\sqrt{1-p}|0\rangle_P).
\end{equation}
By linearity, the same path factor $P$ accompanies every $\rho_{QE}$. Measuring the two arms removes the off-diagonal terms in $P$. Taking the partial trace over $Q$ gives Eq.~\eqref{eq:ind}. Thus $\Pr(S=1)=p$, and the optimal guessing probability given $E$ is $\max(p,1-p)$. \hfill$\square$

For $p=1/4$, Bob can predict failure with $75\,\%$ accuracy simply because direct optical selection is asymmetric. His memory cannot improve that prediction. Whether he returns $H$, $V$ or one photon of an entangled pair, the selection probability remains $25\,\%$. The return enables the decision, and the path measurement supplies the randomness. For $p=0$ or $1$, the decision is deterministic.

In the effective two-basis channel $\mathcal E=(D_Z+D_X)/2$, where $D_b$ dephases in basis $b$, a photon prepared in $H$ returns in the state $|H\rangle\langle H|/2+I/4$. A measurement in $Z$ gives $V$ with probability $1/4$. If an independent basis match of probability $1/2$ is also required, the joint probability is $1/8$. A rotation $R=-i\sigma_y$ applied directly by Bob maps each of the four linear BB84 states to its orthogonal state. The honest-channel rate therefore provides no guarantee for a lottery that uses orthogonality directly.

To retain three labels, Alice uses the preparation basis with probability $q$. In that case she privately applies $I$ or $R$ with equal probability, independently of the return. For any linear preparation with projector $\Pi$, we have $R^\dagger\Pi R=I-\Pi$. The effects for matching polarization, orthogonal polarization and incompatible basis, respectively, are
\begin{equation}
 M_{=}=\tfrac q2 I,\qquad M_{\perp}=\tfrac q2 I,\qquad M_0=(1-q)I .
\end{equation}
For $q=0.6$ the probabilities are $(0.3,0.3,0.4)$. Selecting the orthogonal event gives $p=0.3$, and selecting its complement gives $p=0.7$. The label refers to the reading after Alice's operation. An incompatible basis and a missing click are recorded separately. This variant requires a trusted private choice. The path implementation requires only identification of the splitter arm. When a passive two-basis receiver is reused, the two polarization outcomes within each arm are grouped together.

\section{Fairness under loss}
For a complete binary measurement, the Born rule gives $\Pr(S=1)=\Tr(M_S\rho)$. This equals $p$ for every input if and only if $M_S=pI$. Any eigenvector of $M_S-pI$ with nonzero eigenvalue gives a counterexample if the identity fails. The largest absolute deviation is $\|M_S-pI\|_\infty$.

When the station admits losses, $M_S$ and $M_F$ represent the two valid decisions, and $A=M_S+M_F\le I$ represents physical acceptance. The third effect $I-A$ describes inconclusive trials. If $\Tr(A\rho)>0$, then
\begin{equation}
 \Pr(S=1\mid{\rm click},\rho)-p=
 \frac{\Tr[(M_S-pA)\rho]}{\Tr(A\rho)} .
 \label{eq:loss}
\end{equation}
Selection among accepted clicks has probability $p$ for every admitted state with positive acceptance probability if and only if $M_S=pA$.
The identity makes the numerator of Eq.~\eqref{eq:loss} vanish. Conversely, the numerator must vanish for each state with positive acceptance probability. It also vanishes for zero acceptance because $0\le M_S\le A$. It therefore vanishes on every eigenvector of $M_S-pA$, proving the identity. In the presence of memory, the partial trace gives $\sigma_E^S=p\sigma_E^{\rm click}$ for Bob's subnormalized states. The memory state on accepted turns may differ from its original state if acceptance depends on the input. \hfill$\square$

If $A\succeq aI$ with $a>0$, the conditional bias is bounded by $\|M_S-pA\|_\infty/a$. For constant efficiencies $\eta_1,\eta_0$ in the selected and complementary arms, respectively, and splitter transmittance $T$, we have
\begin{equation}
p_{\rm click}=\frac{T\eta_1}{T\eta_1+(1-T)\eta_0}.
\end{equation}
For $T=0.25$, $\eta_1=0.8$ and $\eta_0=0.6$, one hundred returns yield, on average, 20 selections, 45 unfavorable decisions and 35 losses. Among clicks the selection probability is $20/65=4/13$. In this calibrated model, choosing $T=p\eta_0/[(1-p)\eta_1+p\eta_0]=0.2$ restores $p_{\rm click}=0.25$. This scalar correction requires stable, state-independent efficiencies. Equation~\eqref{eq:loss} gives the general criterion.

\section{Award probability}
\label{app:composicion}
Fix a turn, its prior history $h$ and a valid commitment to $B=u$. Assume that valid returns continue to arrive and that each bit is balanced conditional on its history, including after discarded blocks. For a lossy receiver, this assumption must be checked for the actual acceptance policy. We also exclude session termination based on a partial bit string. For a word $z_1,\ldots,z_b$, the chain rule gives
\[
 \Pr(z_1,\ldots,z_b\mid h,B=u)
 =\prod_{\ell=1}^{b}\Pr(z_\ell\mid h,B=u,z_{<\ell})=2^{-b}.
\]
It suffices to consider $n>1$ and $b=\lceil\log_2 n\rceil$. The probability of discarding a block is $d=1-n/2^b$. For each $y\in\mathbb Z_n$, summing over the number of discarded blocks before the first usable one gives
\[
 \Pr(Y=y\mid h,B=u)=\sum_{j\ge0} d^j2^{-b}=\frac1n,\qquad
 \mathbb E[L]=b\sum_{j\ge0}d^j=\frac{b2^b}{n},
\]
where $L$ counts valid bits. For $n=5$, the probability that two complete blocks are insufficient is $(3/8)^2=9/64$. Let $G_u=\{u,u+1,\ldots,u+m-1\}\bmod n$ be the set of readings that win for this choice, with $G_u=\varnothing$ when $m=0$. The measurement and award probabilities are related by
\[
 \Pr(W=1\mid h,B=u)=\sum_{y\in G_u}\Pr(Y=y\mid h,B=u)=m/n .
\]
The threshold rule $Y<m$ is the special case $u=0$. The participant may register any cyclic shift. For example, directly setting $\Pr(Y=1)=1/4$ in a single binary reading would give match probabilities of $1/4$ and $3/4$ for the two possible choices. The $25\,\%$ matching-based lottery therefore generates four equiprobable readings, exactly one of which wins for each $u$.

The converse direction uses a different assumption. Suppose the secret $B$ is uniform and ideally hidden. For any station view $v$ at receipt issuance, including the station's private randomness, the declared reading $y(v)$ wins for exactly $m$ values of the secret. Let $J$ indicate that a receipt was issued. If the decision to issue it is also determined by $v$, then
\[
 \Pr(W=1,J=1\mid h)=(m/n)\Pr(J=1\mid h).
\]
This equation concerns the mathematical outcome fixed by the receipt. The participant may subsequently fail to open. For computational hiding, the formulation in Proposition 2 applies. This second direction requires that registration, turn selection and observable optical signals reveal no information about $B$.

\section{Uniform fixed-quota allocation}
For every reachable history, assume that the turn is resolved according to the stated law, that a single award decision is recorded and that the roster has a fixed order. Write $(n,m)$ for the counters before a turn and $w$ for its outcome. If $0<m<n$, both updates $(n-1,m-w)$ preserve $0\le m-w\le n-1$. At the boundaries, $m=0$ implies $w=0$ and $m=n$ implies $w=1$. By induction the counters reach $(0,0)$, and exactly $k$ places are awarded.

For a specified subset of $k$ people, multiply the step probabilities along the unique sequence that selects them. At a win the transition numerator counts the places still to be awarded. At a loss it counts the losses remaining. The win numerators run through $k,\ldots,1$, the loss numerators through $N-k,\ldots,1$, and the denominators through $N,\ldots,1$. Hence
\[
 \Pr(\text{specified subset})=\frac{k!(N-k)!}{N!},\qquad
 \Pr(i\ \text{selected})=\frac{\binom{N-1}{k-1}}{\binom Nk}=\frac{k}{N}
\]
for $1\le k\le N$. When $k=0$, the marginal probability is zero. With $N=4$ and $k=2$, the sequence win, loss, win, loss has probability $(2/4)(2/3)(1/2)(1)=1/6$. This joint law requires resolved turns even when opening depends on subsequent cooperation. The rate among voluntary openings can differ from the rate per receipt. The fixed-quota proof is not a liveness or abort-resilience guarantee.

\end{document}